# P-SpikeDTA: A Photonic Neuromorphic Spiking Graph Framework for Drug–Target Affinity Prediction

Shuai Wang[1], Shuiying Xiang[1,2,3]*, Yonghang Chen[1], Xintao Zeng[1], Yanan Han[1], Wanting Yu[1], Guigai Liang[1], Jiale Deng[1], Yahui Zhang[1], Xingxing Guo[1]*, Yue Hao[1,3]

[1] State Key Laboratory of Integrated Service Networks, Xidian University, Xi’an 710071, China.

[2] State Key Discipline Laboratory of Wide Band Gap Semiconductor Technology, Xidian University, Xi'an 710071, China

[3] Xi'an Key Laboratory of Optoelectronic Computing and Brain-like Intelligence, Xidian University, Xi'an 710071, China

*Correspondence: syxiang@xidian.edu.cn, xxguo@xidian.edu.cn

**Abstract**: Drug–target affinity (DTA) prediction is a core computational task that accelerates early-stage drug discovery by quantifying binding affinity between small-molecule candidates and target proteins, helping reduce the cost and time of experimental screening. As large-scale virtual screening continues to expand, computational efficiency and energy consumption have become important considerations for DTA model deployment. We propose P-SpikeDTA, a photonic neuromorphic spiking graph framework for DTA prediction, and verify the deployment of an intermediate graph-representation activation layer on a distributed feedback laser with a saturable absorber (DFB-SA). Built on an Enhanced GraphDTA backbone, P-SpikeDTA introduces dual-stream spiking neural network (SNN) modules. On the Davis and KIBA datasets, P-SpikeDTA maintains competitive predictive performance under the single-time-step configuration and retains reliable generalization capability under unseen-entity settings. On selected test subsets, the DFB-SA laser achieves activation accuracies of 100% and 98.34% on intermediate graph representations. The resulting software-hardware co-inference achieves MSE-based affinity prediction results comparable to software-only inference on the selected subsets. The estimated DFB-SA-based activation-stage energy consumption is 242.45 μJ/sample for Davis and 176.08 μJ/sample for KIBA, with a latency of 2.5 μs/sample for both datasets. Numerical spike outputs based on the Yamada model fully match expected spike responses. This work provides experimental evidence for the feasibility of integrating photonic nonlinear activation into spiking graph-based DTA prediction, supporting further exploration of photonic neuromorphic computing for drug discovery applications.

## 1. Introduction

Drug–target affinity (DTA) prediction is a core task in drug discovery, virtual screening, and drug repositioning[1-4].

It aims to estimate the binding strength between candidate molecules and protein targets[4-6]. Given that the average cost of developing a new drug is approximately USD 1.31 billion[7], and that the process from discovery to approval by the U.S. Food and Drug Administration (FDA) can take approximately 17 years[8], rapid and accurate prediction of drug–target binding affinity plays a critical role in narrowing the scope of experimental screening, reducing development costs, and improving the efficiency of early-stage drug discovery[9,10]. Early computational DTA approaches relied predominantly on manually constructed similarity features and traditional machine learning algorithms, with representative methods including KronRLS[11] and SimBoost[4]. With the advancement of deep learning, DeepDTA[5] and WideDTA[12] enabled direct representation learning from Simplified Molecular Input Line Entry System (SMILES) strings[13] and protein amino acid sequences. Nevertheless, the inherent one-dimensional nature of SMILES limits its capacity to encode the full topological connectivity of molecular structures. To overcome this bottleneck, GraphDTA framed drugs as molecular graphs and adopted graph neural networks to model atom- and bond-level structural relationships, ushering in a paradigm shift in DTA from sequence-based modeling to graph representation learning[6]. More recent advances have further expanded this line of work: MGraphDTA captured multiscale local and global molecular structures via deep graph neural networks[14]; 3DProtDTA refined target representations using predicted three-dimensional protein structures[15]; and PocketDTA integrated 3D drug structures, target binding pockets, and multimodal fusion modules, pushing forward the state of the art in both DTA prediction accuracy and model interpretability[16]. Recent studies have also explored nonlinear modeling and graph-based representation learning in biological and drug-related tasks, including scRNA-seq dropout recovery [17], circRNA function prediction [18], and miRNA-mediated drug sensitivity prediction [19]. These studies highlight the importance of effective feature representation for complex biological data.

Despite continuous improvements in DTA prediction performance, existing research has primarily emphasized predictive accuracy, while the computational efficiency of DTA models in large-scale screening applications also warrants attention. As modern DTA models increasingly incorporate graph encoders, multimodal fusion modules, and three-dimensional structural information, their inference pipelines require greater memory access, denser matrix operations, and more frequent nonlinear activations. In conventional von Neumann computing architectures, data transfers between memory and processing units can introduce additional latency and energy overhead [20], motivating the exploration of alternative computing paradigms, including photonic neuromorphic computing [21-23]. Large-scale virtual screening can involve millions to billions of candidate compounds, making computational time and energy consumption important considerations for practical drug discovery applications [24,25]. As bio-inspired computing frameworks that encode information via discrete spikes, spiking neural networks (SNNs) feature intrinsically event-driven operation, sparse activation, and hardware-friendly computation, thereby opening promising avenues for building low-power neuromorphic inference architectures[26-29]. Photonic spiking neural networks (PSNNs) further merge photonic computing with spike-based information processing, offering a pathway toward high-speed, energy-efficient neuromorphic computation[22,30,31]. Recent work has validated the performance of PSNNs across tasks including pattern recognition, image classification, and reinforcement learning[22,31-33]. Representative hardware implementations include photonic spiking neurons realized with vertical-cavity surface-emitting lasers (VCSELs)[32,34,35], optoelectronic SNN hardware implementing the Izhikevich model[36], and photonic spiking neuron chips based on Fabry–Perot lasers with saturable absorbers (FP-SAs)[21]. These developments collectively demonstrate the substantial potential of photonic spiking computing for low-latency, energy-efficient neuromorphic systems. Previous theoretical studies have demonstrated that, under specific conditions, semiconductor lasers with saturable absorbers can exhibit LIF-like dynamics [37]. Furthermore, distributed feedback lasers with saturable absorbers (DFB-SAs) can generate neuron-like dynamic behaviors, including threshold activation, temporal integration, and refractory periods under external optical injection, and have been successfully deployed to implement nonlinear spiking activation in photonic neuromorphic systems[33,38-41]. However, a unified framework for drug–target affinity prediction that integrates molecular graph representation learning, low-time-step spiking computation, and photonic spiking activation remains largely underexplored.

In this study, we propose P-SpikeDTA, a photonic spiking graph framework for drug–target affinity prediction, and experimentally implement the photonic activation of an intermediate graph-representation layer on a DFB-SA-based neuromorphic chip. The main contributions of this work can be summarized as follows:

1. We construct an Enhanced GraphDTA backbone with improved predictive performance through structural refinement of the protein encoding branch. This backbone strengthens target representation learning and provides a reliable feature foundation for subsequent spiking modeling and photonic chip-based physical verification.

2. We propose P-SpikeDTA, a photonic neuromorphic spiking graph framework tailored for DTA prediction. Built upon the Enhanced GraphDTA backbone, P-SpikeDTA incorporates dual-stream SNN modules and adopts a single-time-step ($T = 1$) configuration, enabling low-time-step spiking representations that are suitable for photonic physical activation while maintaining competitive predictive performance.

3. We physically implement the intermediate graph-representation activation layer in the drug branch of P-SpikeDTA using a DFB-SA laser and perform software-hardware co-inference experiments on two benchmark datasets. On selected Davis and KIBA test subsets, the hardware activation accuracy reaches 100% and 98.34%, respectively. The measured activation outputs are fed back into the software model, yielding MSE-based affinity prediction results comparable to software-only inference on the selected subsets and demonstrating the feasibility of the proposed software-hardware co-inference pipeline. The estimated energy consumption of the photonic nonlinear activation stage is 242.45 μJ/sample for Davis and 176.08 μJ/sample for KIBA under the assumed parallel DFB-SA configuration, with an activation-stage latency of approximately 2.5 μs/sample for both datasets. Additionally, Yamada-model numerical simulations achieve 100% activation accuracy across the complete Davis and KIBA test sets.

# 2. Methods

## 2.1 Overall framework of P-SpikeDTA

We propose P-SpikeDTA, a photonic neuromorphic spiking graph framework for drug–target affinity prediction. Built upon the representation learning capacity of the Enhanced GraphDTA backbone, the framework incorporates SNN modules into both the molecular graph encoding branch and the protein sequence branch, mapping the learned DTA feature representations into low-time-step spiking representations. The software-hardware co-inference workflow is further established by extracting graph representations before the activation layers, physically activating them using a DFB-SA laser and feeding the measured activation outputs back into the software-side network.

As shown in Fig. 1(a), P-SpikeDTA adopts a dual-branch input architecture, with molecular graphs for drugs and amino acid sequences for targets. For drug inputs, SMILES strings are converted into two-dimensional molecular graphs using the open-source cheminformatics toolkit RDKit[42], where atoms correspond to graph nodes and chemical bonds to graph edges. Each atom node is encoded as a multidimensional binary feature vector, containing chemical attributes such as atom type, node degree, number of neighboring hydrogen atoms, implicit valence, and aromaticity[43]. For protein inputs, each amino acid sequence is first mapped to integer indices through a predefined character mapping dictionary. To facilitate batch training and convolutional encoding, all sequences are uniformly truncated or padded to 1000 amino acid residues, with shorter sequences padded with zeros. The fixed-length integer sequences are then fed into an embedding layer and mapped to 128-dimensional continuous vector representations, which serve as the input to the subsequent one-dimensional convolutional neural network (1D-CNN) in the protein branch. The drug branch extracts molecular topological structures and atom-neighborhood features, whereas the protein branch extracts amino acid sequence features. The two modality representations are then processed through pooling, fully connected transformations, and feature fusion, after which a multilayer perceptron outputs a continuous predicted drug–target affinity value.

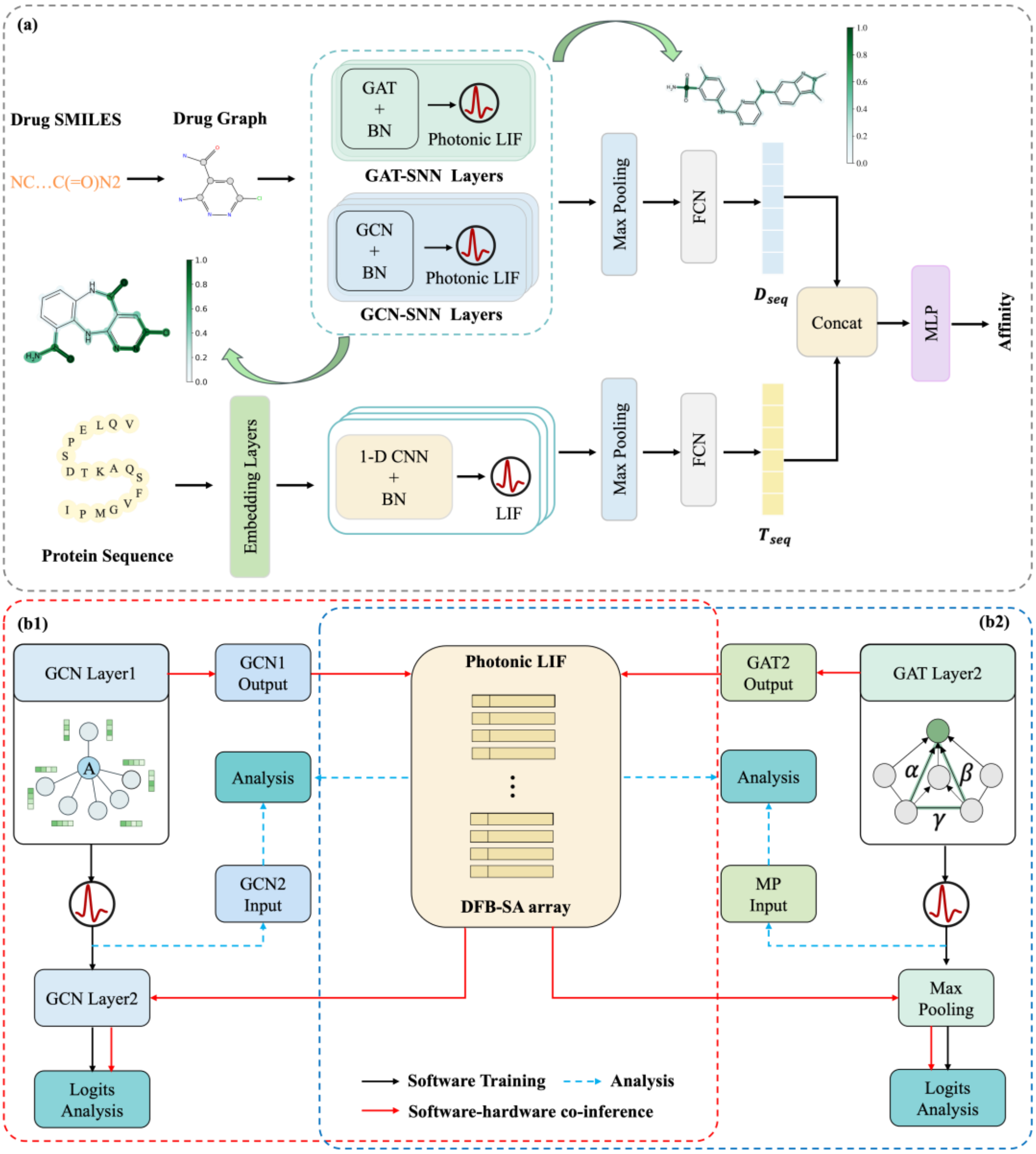

Fig. 1 Overall framework of P-SpikeDTA and the software-hardware co-inference framework. (a) Overall framework of P-SpikeDTA, a photonic neuromorphic spiking graph framework for drug–target affinity prediction; (b1,b2) software-hardware co-inference framework. The DFB-SA activation array illustrated in (b1, b2) represents a conceptual parallel implementation. In the present hardware experiments, the activation channels are processed sequentially using a single DFB-SA laser.

Compared with the original GraphDTA model, Enhanced GraphDTA mainly reconstructs the protein-encoding branch to obtain more compact target sequence representations. Built upon this optimized backbone, P-SpikeDTA further incorporates dual-stream SNN modules into both the drug graph branch and the protein sequence branch. In these modules, leaky integrate-and-fire (LIF) neurons are used as spike-generation units to transform continuous features into spiking responses. Additionally, batch normalization (BN) layers are introduced prior to spike generation to normalize and calibrate feature distributions[44-46]. In this framework, Enhanced GraphDTA serves as the predictive backbone, while the dual-stream SNN modules and the DFB-SA-based physical activation of a selected intermediate graph-representation layer constitute the spiking and photonic components of P-SpikeDTA.

We evaluate the model on two DTA benchmark datasets, Davis[47] and KIBA[48]. The Davis dataset mainly contains kinase targets and their small-molecule ligands, whereas the KIBA dataset provides a larger-scale collection of kinase inhibitor activity data[47,48]. Subsequent model construction and software-hardware co-inference validation are conducted based on these two benchmark datasets. Unless otherwise specified, P-SpikeDTA hereafter refers to the single-time-step ($T = 1$) configuration. This setup delivers competitive predictive accuracy while minimizing temporal steps and aligning with the threshold-based activation properties of the DFB-SA laser, making it the primary hardware-oriented configuration for our study. To further explain this selection, Section 4 compares the predictive performance of $T = 1$, $T = 2$, and $T = 4$ at the algorithmic level and discusses the trade-off between predictive performance and the estimated latency and energy consumption of the photonic activation stage.

## 2.2 Enhanced GraphDTA backbone and graph encoders

Drug molecules naturally have graph-structured representations, in which atoms can be treated as nodes and chemical bonds as edges. Compared with sequence-based approaches that encode drugs as one-dimensional SMILES strings, graph neural networks can directly propagate features over molecular topologies, thereby more effectively capturing atom neighborhoods, local functional groups, and global molecular structural information[4]. In the drug branch, we adopt two representative graph encoders for molecular representation learning: the graph convolutional network (GCN)[49] and the graph attention network (GAT)[50]. Specifically, GCN propagates and aggregates features among neighboring atoms through the adjacency matrix and degree normalization, whereas GAT adaptively learns the contribution of neighboring atoms to the central atom through an attention mechanism, allowing key atomic neighborhoods to be more flexibly emphasized[49,50]. These two encoders represent two fundamental message-passing paradigms in molecular graph representation learning: topology-normalized propagation and attention-weighted neighbor selection. Detailed descriptions of these two graph encoders are provided in Supplementary Material S1.1.

We construct the Enhanced GraphDTA backbone based on the original GraphDTA framework. The main modifications to this backbone focus on the protein sequence encoding branch of GraphDTA, rather than the GAT or GCN graph encoders themselves. Specifically, the protein encoding branch is revised in three aspects. First, the input tensor layout of the one-dimensional convolutional layer is explicitly aligned with the channel-first input convention of 1D-CNNs. Specifically, the embedding output is permuted from [batch, length, channel] to [batch, channel, length], allowing convolutional kernels to slide along the amino acid sequence dimension while treating embedding features as input channels. Second, the Flatten operation is replaced with MaxPooling to yield more compact sequence representations. Finally, the protein sequence encoder is extended into a multilayer 1D-CNN structure to improve its capacity to capture local sequence patterns. These modifications are uniformly applied to the different graph encoder backbones used in this study, providing a more reliable target representation foundation for subsequent spiking modeling.

GCN and GAT are selected as representative graph encoders, as they capture two distinct and complementary message-passing paradigms in molecular graph representation learning. Our objective is not to exhaustively optimize all GraphDTA variants or pursue the upper bound of software-based DTA performance, but to construct an algorithmic backbone with a clear structure, reliable predictive behavior across repeated experiments, and suitability for subsequent spiking modeling and photonic activation validation. Under a consistent train-test split, the GAT and GCN backbones were compared using the same protein-branch reconstruction strategy. Guided by the dataset-specific performance advantages observed in the experiments, we adopt the GAT configuration for the Davis dataset and the GCN configuration for the KIBA dataset for all subsequent analyses. Quantitative results supporting this graph encoder selection and the effectiveness of protein-branch reconstruction are reported in Section 3.1.

## 2.3 Software-hardware co-inference framework

We design a software-hardware co-inference framework based on the DFB-SA laser[22,33,39], to evaluate the feasibility of photonic physical activation for intermediate graph representations in the single-time-step P-SpikeDTA. After software-side model training, pre-LIF graph representations are extracted from a selected graph encoding layer before activation by the LIF neurons and then injected into the DFB-SA laser for physical activation. The measured hardware activation outputs are compared with the corresponding software activation results, and hardware activation accuracy is used to quantify the consistency of DFB-SA-based physical activation for intermediate graph representations. The hardware activation results are then fed back to the software side to replace the corresponding software activation results and are further processed by the subsequent network layers, drug–target feature fusion module, and regression prediction module to obtain affinity prediction results under software-hardware co-inference.

For each dataset, we employ its corresponding optimal graph encoder configuration, and extract intermediate graph representations from a designated layer as inputs to DFB-SA-based photonic activation. The overall architecture of the software-hardware co-inference pipeline is schematically depicted in Figs. 1(b1) and 1(b2). For the Davis dataset, the model adopts the GAT configuration, and the pre-LIF graph representations are extracted from the second GAT layer with a channel dimension of 128. For the KIBA dataset, the model follows the GCN configuration, and the pre-LIF graph representations are extracted from the first GCN layer with a channel dimension of 78. For both datasets, the graph representations of the first five drug molecules in the test set are selected as the subset for physical activation validation, which is used to evaluate the hardware activation accuracy of the DFB-SA laser for intermediate graph representations.

The 128 and 78 channels represent the feature dimensions of the extracted pre-LIF graph representations, rather than the number of physical DFB-SA devices. In the present experiments, a single DFB-SA laser is employed to sequentially process the activation inputs from different channels. Since the nonlinear activation operation is element-wise and independent across channels, the same DFB-SA laser can be reused to implement the activation of different channels under identical operating conditions. The measured spiking responses are then fed back into the software network for subsequent affinity prediction.

## 2.4 Experimental setup

As shown in Fig. 2(a), we constructed an experimental platform for a photonic spiking neuron based on a single DFB-SA laser to implement physical nonlinear activation of intermediate graph representations in P-SpikeDTA ($T = 1$). The pre-LIF graph representations extracted on the software side are first subjected to amplitude normalization and then sent to a field-programmable gate array (FPGA), which generates the corresponding electrical signals. These electrical signals are amplified by an electronic amplifier (EA) and then applied into a Mach–Zehnder modulator (MZM, Fujitsu

FTM7928FB), where they are modulated onto the optical carrier provided by a tunable laser (TL). The modulated optical signals then pass through a polarization controller (PC) to adjust the polarization state and are injected into the DFB-SA laser through an optical circulator (CIRC). The optical spike responses generated by the DFB-SA laser are converted into electrical signals by a photodetector (PD, Agilent HP11982A) and recorded using an oscilloscope (OSC, Keysight DSOZ592A) for subsequent comparison with the software activation results. An optical coupler (OC) is used to split part of the input optical signal for synchronous monitoring of the injection waveform. A laser diode controller (LDC, ILX Lightwave LDC3724B) controls the temperature and gain-section bias current of the DFB-SA laser, whereas a voltage source (VS) provides stable voltages for the modulator and the saturable absorber section of the DFB-SA laser.

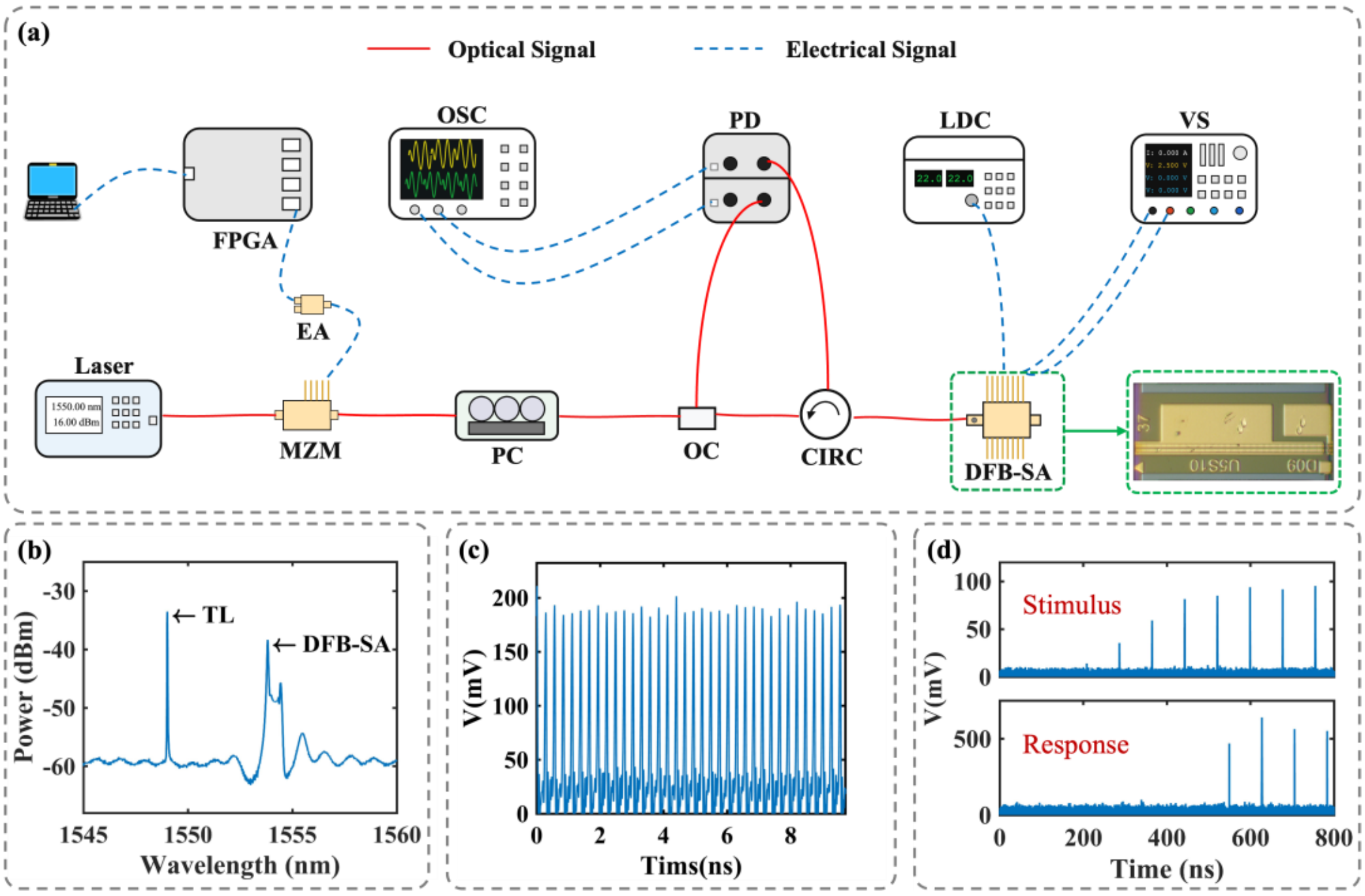

Fig. 2 Experimental setup and characteristics of the DFB-SA-laser-based photonic spiking neuron. (a) Experimental setup for the activation layer of drug–branch graph representations in the P-SpikeDTA framework. TL: tunable laser; FPGA: field-programmable gate array; EA: electronic amplifier; MZM: Mach–Zehnder modulator; PC: polarization controller; OC: optical coupler; CIRC: optical circulator; PD: photodetector; OSC: oscilloscope; LDC: laser diode controller; VS: voltage source. The inset shows a magnified microscopic image of the DFB-SA structure. (b) Spectra of the TL and DFB-SA laser. (c) Temporal trace of the DFB-SA laser in the self-pulsation state. (d) Stimulus and threshold activation response of the DFB-SA laser under operating conditions with the temperature fixed at 22 °C, gain current $I_G$ = 24.9 mA, and reverse bias voltage $V_{SA}$ = -1.335 V.

Figure 2(b) shows the optical spectrum of the TL and DFB-SA laser, and Fig. 2(c) presents the self-pulsation temporal trace of the DFB-SA laser under specific bias conditions, reflecting the intrinsic high-frequency pulse oscillation of the device in the absence of external modulation. Figure 2(d) shows the threshold activation response of the DFB-SA laser under external optical stimulus injection, where a pronounced spike output is generated only when the input intensity exceeds a specific physical threshold. Before the activation measurements, the gain-section current and saturable-absorber reverse bias voltage are adjusted using input signals near the transformed software activation threshold to align the effective physical activation threshold with the normalized reference. Following this calibration, the operating temperature of the DFB-SA laser is maintained at 22 °C, the gain-section bias current is set to $I_G$ = 24.9 mA, and the reverse bias voltage of the saturable absorber section is set to $V_{SA}$ = -1.335 V.

## 2.5 Theoretical model of the DFB-SA laser

The Yamada model can be used to analyze the dynamic characteristics of the DFB-SA laser[51]. In this study, we modify the Yamada model to simulate the photonic spiking response of the DFB-SA laser under external optical injection. For simplicity, the model does not consider carrier diffusion between the gain section and the saturable absorber section. Therefore, the Yamada model can be expressed as follows:

$$\frac{\mathrm{d}N_1}{\mathrm{d}t} = \frac{I}{eV_1} - \frac{N_1}{\tau_s} - \frac{\Gamma_1 \mathrm{g}_1}{V_1}(N_1 - N_{g_1})S \tag{1}$$

$$\frac{\mathrm{d}N_2}{\mathrm{d}t} = -\frac{N_2}{\tau_s} - \frac{\Gamma_2 \mathrm{g}_2}{V_2}(N_2 - N_{g_2})S \tag{2}$$

$$\frac{\mathrm{d}S}{\mathrm{d}t} = [\Gamma_1 g_1(N_1 - N_{g_1}) + \Gamma_2 g_2(N_2 - N_{g_2})]S - \frac{S - S_{ext}}{\tau_{ph}} + \beta_{sp}\frac{N_1 V_1}{\tau_s} \tag{3}$$

where the subscripts 1 and 2 denote the gain section and the saturable absorber section, respectively. $N$ denotes the carrier density, $g$ the gain coefficient, $\Gamma$ the confinement factor, $V$ the cavity volume, $\tau_{ph}$ and $\tau_s$ the photon lifetime and carrier lifetime, respectively, and $N_g$ the transparency carrier density. $S_{ext}$ denotes the number of externally injected photons, $\beta_{sp}$ is the spontaneous emission coefficient, and $I$ denotes the bias current of the gain section. The parameter values used in the model are listed in Supplementary Table S1.

The Yamada model describes the nonlinear carrier–photon dynamics underlying the threshold-triggered optical spiking response of the DFB-SA laser. In the T = 1 configuration of P-SpikeDTA, the mapping between software LIF neurons and the DFB-SA laser is established at the functional level of nonlinear spike activation. Through the input normalization and threshold-alignment procedure described in Section 2.4, the physical spiking response of the DFB-SA laser is employed to replace the selected software LIF activation. This functional correspondence does not imply complete dynamical equivalence between the two systems.

## 2.6 Benchmarks and evaluation metrics

To ensure direct comparability with GraphDTA, we use the exact predefined train–test splits established in the original GraphDTA benchmark framework[5,6]. All experiments for GraphDTA, Enhanced GraphDTA, and P-SpikeDTA are repeated five times with different random seeds. The mean and standard deviation of these results are used for final model evaluation, reflecting model predictive accuracy and experimental stability, respectively. Given that all compared models use identical train–test splits for each random seed, two-sided paired t-tests are performed on the five matched runs. To account for multiple comparisons, Holm correction is applied across comparisons within each evaluation metric, and Holm-adjusted p-values below 0.05 are considered statistically significant. Further details of the statistical testing procedure and corresponding calculations are provided in Supplementary Material S1.2. All implementations are built in Python 3.10.19 with PyTorch 2.9.1[52] under a unified environment, with training and evaluation run on an NVIDIA GeForce RTX 5090 GPU server. Key hyperparameters are optimized using grid search, and the search ranges and selected values are provided in Supplementary Table S2.

Mean squared error (MSE) and concordance index (CI)[53] are adopted as the primary evaluation metrics. MSE measures the numerical deviation between the predicted affinity values and the ground-truth affinity values, and is defined as follows:

$$MSE = \frac{1}{n} \sum_{i=1}^{n} (P_i - Y_i)^2 \tag{4}$$

where $P_i$ represents the predicted affinity of the *i-th* sample, $Y_i$ the corresponding ground-truth affinity, and $n$ the total number of samples. A lower MSE indicates a smaller overall error between the predicted and ground-truth affinity values.

CI measures the model’s ability to predict the relative ranking of affinities among different drug–target samples[53], and is defined as follows:

$$CI = \frac{1}{Z} \sum_{d_i > d_j} h(b_i - b_j) \tag{5}$$

where $d_i$ and $d_j$ denote the ground-truth affinities of two samples, respectively, with $d_i > d_j$; $b_i$ and $b_j$ denote the corresponding predicted values, respectively, and Z is the normalization constant. Here, $h(\cdot)$ is a step function:

$$h(x) = \begin{cases} 0, & \text{if} \quad x < 0; \\ 0.5, & \text{if} \quad x = 0; \\ 1, & \text{if} \quad x > 0 \end{cases} \tag{6}$$

A CI value closer to 1 indicates greater consistency in the model’s predicted ranking of sample affinities. In addition to MSE and CI, we use the Pearson correlation coefficient (Pearson) and Spearman rank correlation coefficient (Spearman) as auxiliary evaluation metrics. The corresponding definitions are provided in Supplementary Material S1.3.

# 3. Results

## 3.1 Enhanced GraphDTA backbone reconstruction and stage-wise ablation

Prior to presenting the dual-stream SNN modules, we first evaluate the performance of the Enhanced GraphDTA backbone. Figure 3 outlines the reconstruction pipeline of the protein branch and the corresponding stage-wise ablation results. Specifically, Fig. 3(a1) corresponds to the protein branch of the original GraphDTA, composed primarily of a single-layer 1D-CNN and a Flatten layer. Figure 3(a2) shows the reconstructed protein branch, which incorporates a channel-first tensor layout for 1D-CNN, a three-layer 1D-CNN stack and a MaxPooling layer.

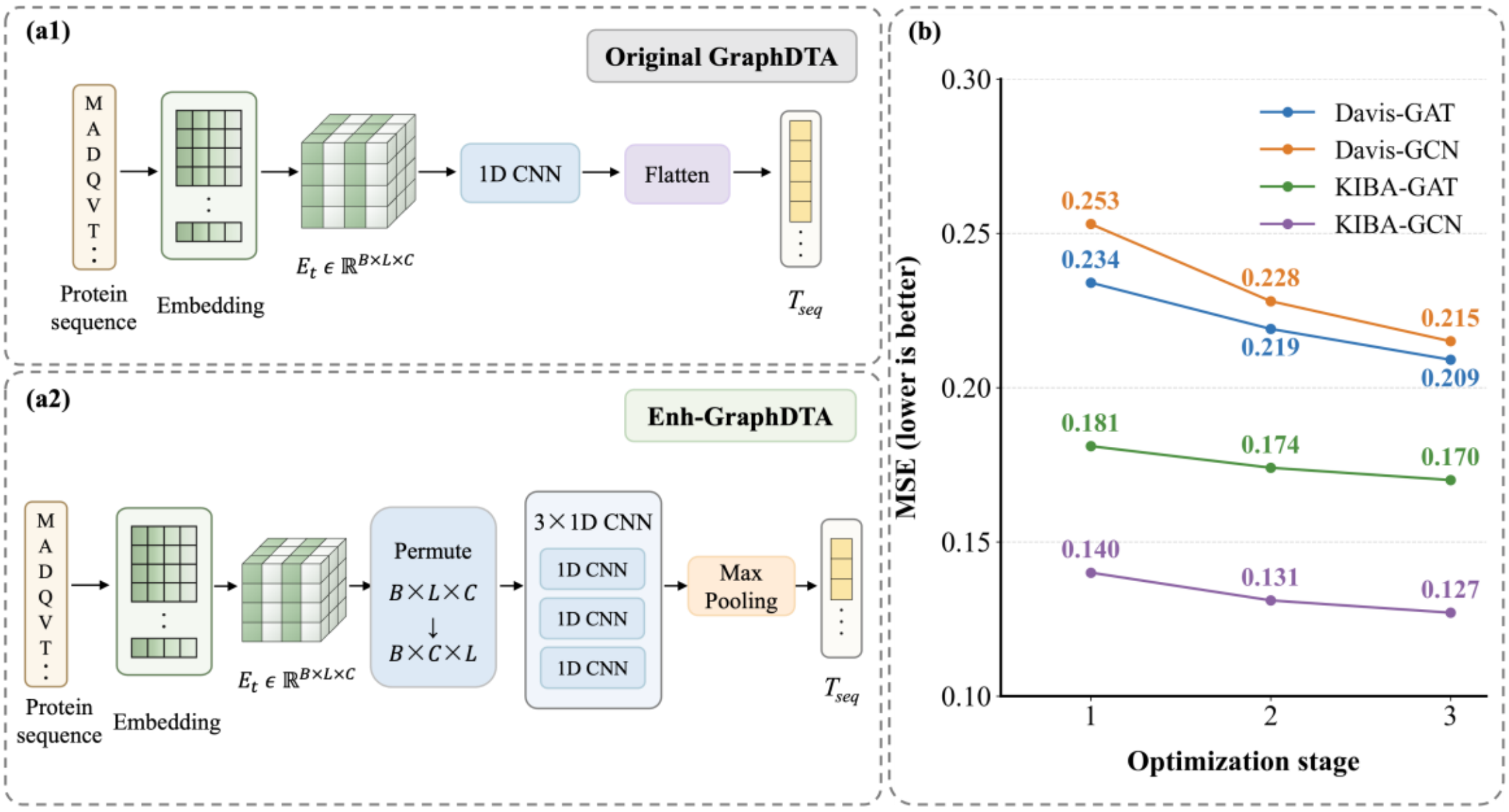

Fig. 3 Protein-branch reconstruction and stage-wise ablation of the Enhanced GraphDTA. (a1) Original GraphDTA protein branch; (a2) Redesigned protein branch with a channel-first tensor layout for the 1D-CNN, a three-layer 1D-CNN encoder, and MaxPooling; (b) Stage-wise ablation results on the Davis and KIBA datasets. Stage 1: original GraphDTA protein branch; Stage 2: Stage 1 with permutation-based tensor-layout alignment and MaxPooling; Stage 3: Stage 2 with three-layer 1D-CNN.

To quantify the impact of each structural modification on model performance, we decompose the protein branch optimization into three incremental stages. Stage 1 corresponds to the original protein branch architecture of the original

GraphDTA, serving as the baseline. Stage 2 builds on Stage 1 by introducing a channel-first tensor layout for the 1D-CNN and MaxPooling. Stage 3 further upgrades the protein encoder to a three-layer 1D-CNN architecture. All MSE values reported in Fig. 3(b) are averaged over five independent runs with distinct random seeds. Across the three optimization stages, MSE decreases consistently across all four model configurations on both the Davis and KIBA datasets. Specifically, MSE for Davis-GAT drops from 0.234 to 0.219 and then to 0.209, whereas MSE for Davis-GCN declines from 0.253 to 0.228 and then to 0.215. The same downward trend is reproduced on the KIBA dataset. These results indicate that tensor-layout alignment, pooling adjustment, and multilayer convolutional extension in the protein branch reduce the affinity prediction error and provide a more robust algorithmic foundation for subsequent spiking modeling in P-SpikeDTA.

After reconstructing the protein branch, we further compare the performance of the GAT and GCN graph encoder backbones on different datasets. Following the identical training and evaluation protocols used in DeepDTA and GraphDTA, the GAT variant achieves an MSE of 0.209 on the Davis dataset, outperforming the GCN variant (MSE = 0.215). The opposite trend is observed on the KIBA dataset, where the GCN variant yields an MSE of 0.127, surpassing the GAT variant with an MSE of 0.170. Accordingly, we adopt the GAT encoder for the Davis dataset and the GCN encoder for the KIBA dataset in all subsequent experiments.

Importantly, this dataset-specific encoder selection reflects performance patterns under our experimental setup and does not indicate a general superiority of GAT or GCN across all DTA benchmarks. All subsequent analyses, including P-SpikeDTA performance evaluation, software-hardware co-inference, and graph-representation interpretability assessment, are performed using this dataset-matched encoder configuration.

## 3.2 Predictive performance evaluation of P-SpikeDTA

Figure 4 presents the training behavior and prediction consistency of P-SpikeDTA on the two benchmark datasets. Figures 4(a) and 4(c) show the loss convergence curves on the Davis and KIBA training sets, respectively. Figures 4(b) and 4(d) present scatter plots of predicted versus ground-truth affinities on the corresponding test sets, with data points clustering tightly along the $y = x$ reference line and yielding Pearson correlation coefficients of 0.841 and 0.896, respectively. These results demonstrate that P-SpikeDTA retains the ability to learn a consistent affinity mapping relationship under the single-time-step spiking configuration, providing a reliable algorithmic foundation for subsequent validation of photonic hardware activation of intermediate graph representations.

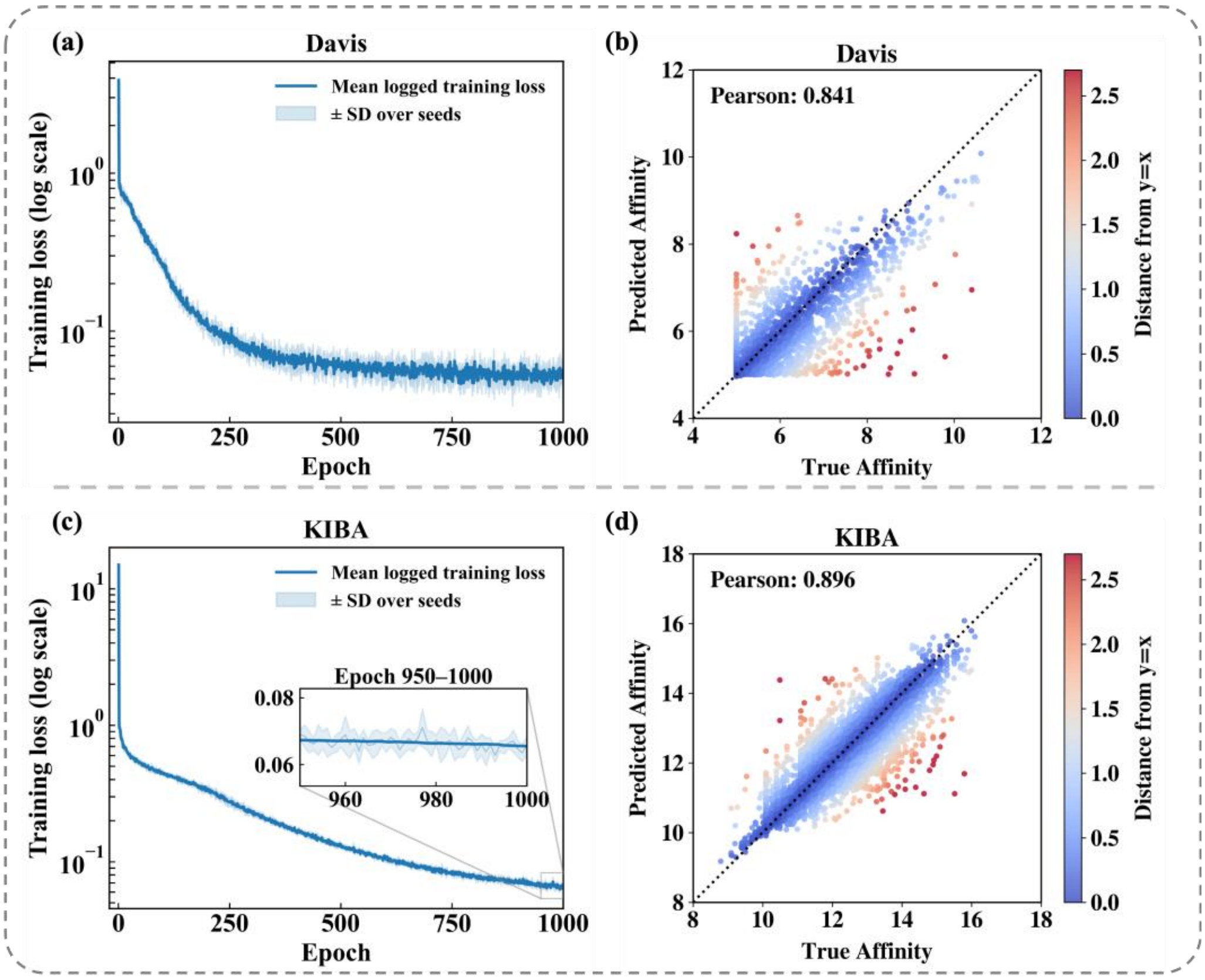

Fig. 4 Training convergence and prediction consistency analysis of P-SpikeDTA on benchmark datasets. (a,c) Training loss convergence curves of P-SpikeDTA on the Davis and KIBA training sets, where the solid lines indicate the mean training loss across five random seeds and the shaded regions indicate the standard deviation; (b,d) Scatter plots of predicted affinities versus ground-truth affinities on the Davis and KIBA test sets from one selected random seed, where the dashed line indicates y=x, and the color indicates the absolute deviation of each sample from $y = x$.

We compare the Enhanced GraphDTA and P-SpikeDTA with representative baseline models. Table 1 summarizes the MSE and CI results on the Davis and KIBA datasets, and the complete performance results including Pearson and Spearman correlation coefficients are listed in Supplementary Tables S3 and S4.

**Table 1** Performance comparison analysis of P-SpikeDTA and other models on benchmark datasets.

| Dataset | Model | Proteins | Compounds | MSE ↓ | CI ↑ |
| --- | --- | --- | --- | --- | --- |
| Davis | KronRLS[a] | SW | PS | 0.379 | 0.871 |
| | SimBoost[a] | SW | PS | 0.282 | 0.872 |
| | DeepDTA[a] | CNN | CNN | 0.261 | 0.878 |
| | WideDTA[b] | CNN+PDM | CNN+LMCS | 0.262 | 0.886 |
| | GraphDTA | CNN | GAT | 0.234 ± 0.004 | 0.892 ± 0.004 |
| | Enhanced GraphDTA (Ours) | CNN | GAT | **0.209 ± 0.003** | **0.903 ± 0.002** |
| | P-SpikeDTA (Ours) | CNN+SNN | GAT+SNN | 0.236 ± 0.002 | 0.893 ± 0.003 |
| KIBA | KronRLS[a] | SW | PS | 0.411 | 0.782 |
| | SimBoost[a] | SW | PS | 0.222 | 0.836 |
| | DeepDTA[a] | CNN | CNN | 0.194 | 0.863 |
| | WideDTA[b] | CNN+PDM | CNN+LMCS | 0.179 | 0.875 |
| | GraphDTA | CNN | GCN | 0.140 ± 0.002 | 0.889 ± 0.002 |
| | Enhanced GraphDTA (Ours) | CNN | GCN | **0.127 ± 0.002** | **0.899 ± 0.002** |
| | P-SpikeDTA (Ours) | CNN+SNN | GCN+SNN | 0.134 ± 0.001 | 0.893 ± 0.001 |

[a] These results are from DeepDTA[5]. [b] These results are from WideDTA[12]. Bold values indicate the best performance for each metric, and ↑/↓ indicates that a larger/smaller value corresponds to better model performance.

As shown in Table 1, Enhanced GraphDTA achieves consistent performance improvements on both benchmark datasets. On the Davis dataset, the MSE of Enhanced GraphDTA decreases from 0.234 ± 0.004 for the original GraphDTA to 0.209 ± 0.003, while the CI increases from 0.892 ± 0.004 to 0.903 ± 0.002. Similar results are also obtained on the KIBA dataset. Compared with representative baseline models such as KronRLS, SimBoost, DeepDTA, and WideDTA, Enhanced GraphDTA also achieves lower prediction errors and higher concordance indices on both benchmark datasets. These findings are consistent with the stage-wise ablation results presented in Section 3.1, confirming that reconstruction of the protein branch effectively boosts the representational capacity of the GraphDTA backbone. Paired statistical tests further confirm that the MSE reductions achieved by Enhanced GraphDTA relative to GraphDTA are significant on both Davis (Holm-adjusted $p = 0.0157$) and KIBA (Holm-adjusted $p = 0.0064$), whereas the corresponding CI differences do not remain significant after correction($p > 0.05$).

Building on this optimized backbone, we further evaluate P-SpikeDTA after introducing the dual-stream SNN modules. Compared with Enhanced GraphDTA, the MSE of P-SpikeDTA increases from 0.209 to 0.236 on Davis and from 0.127 to 0.134 on KIBA, while the CI decreases from 0.903 to 0.893 and from 0.899 to 0.893, respectively. Paired statistical tests indicate that the MSE differences are significant on both Davis (Holm-adjusted $p = 0.0058$) and KIBA (Holm-adjusted $p = 0.0326$). The CI difference is also significant on Davis (Holm-adjusted $p = 0.0089$), but not on KIBA ($p > 0.05$). Compared with the original GraphDTA, P-SpikeDTA exhibits a marginally higher MSE (0.236 vs. 0.234) but comparable CI (0.893 vs. 0.892) on Davis, whereas it improves both MSE (0.134 vs. 0.140) and CI (0.893 vs. 0.889) on KIBA. As CI evaluates the consistency of relative affinity rankings, these results indicate that P-SpikeDTA maintains competitive affinity-ranking capability despite some loss in predictive accuracy relative to Enhanced GraphDTA. The observed decrease in predictive accuracy may stem from information compression during discrete spike encoding under the $T = 1$ configuration. Although the introduction of spiking computation does not consistently improve predictive accuracy, it enables low-time-step spiking representations suitable for DFB-SA-based physical activation, providing a foundation for subsequent software–hardware co-inference validation.

## 3.3 Software-hardware co-inference results

After confirming the competitive predictive capability of the single-time-step P-SpikeDTA, we further evaluate its software-hardware co-inference performance. The Davis test subset used for physical activation validation comprises 22,656 activation samples, and the hardware activation accuracy reaches 100%. The selected KIBA test subset contains 10,998 activation samples, with a corresponding hardware activation accuracy of 98.34%. Here, a channel refers to one feature dimension of the extracted pre-LIF graph representation. For each dataset, the activation inputs associated with the different channels of the five selected test molecules are sequentially processed using the same DFB-SA laser. The experimentally measured spiking responses are compared with the corresponding software activation outputs, with representative results shown in Figs. 5(a1)–5(d2). On the Davis dataset, Figs. 5(a1) and 5(a2) show the correctly matched peak response of channel 4 in the fourth molecule of the test set, and Figs. 5(b1) and 5(b2) show the correctly matched peak response of channel 120 in the second molecule of the test set. On the KIBA dataset, Figs. 5(c1) and 5(c2) show the correctly matched peak response of channel 28 in the fifth molecule of the test set. In contrast, Figs. 5(d1) and 5(d2) show a non-matching case of channel 16 in the third molecule of the test set. In this case, the DFB-SA laser fails to generate peaks at 0.86 μs and 1.05 μs.

Further analysis of activation mismatches for the KIBA dataset with the GCN encoder reveals that 183 samples exhibit discrepancies between hardware-measured activation outputs and software reference outputs, with 180 cases corresponding to missed activation events. Figures 5(e) and 5(f) show the activation mismatch heatmap and the activation mismatch distribution across different drug molecules in the KIBA dataset, respectively. Supplementary Fig. S1 provides more detailed activation mismatch results for the KIBA-GCN route. Given that the present hardware experiments are conducted at a fixed calibrated operating point, future work should systematically evaluate the effects of temperature fluctuations, bias-current drift, and optical-injection-power variations on activation accuracy.

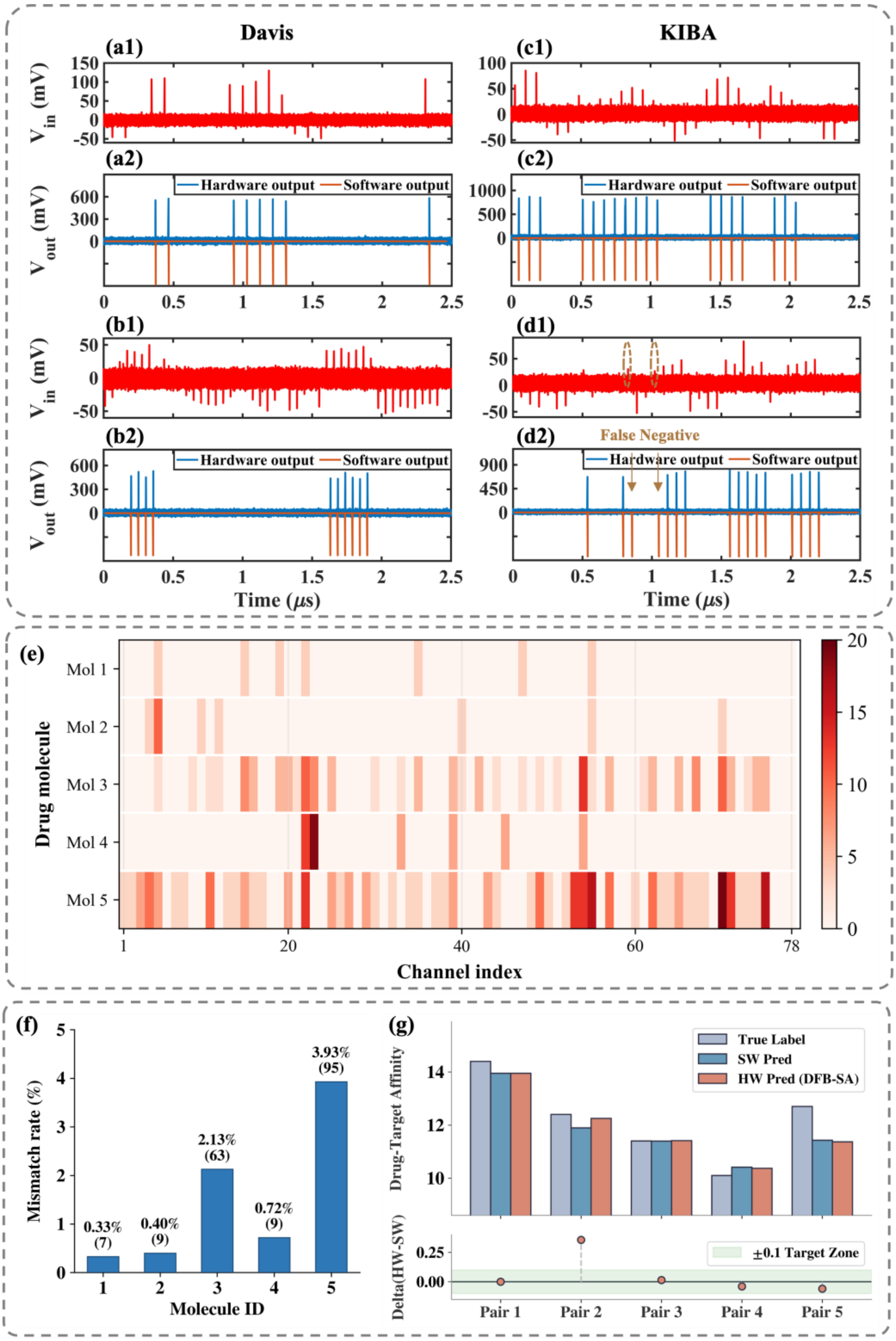

Fig. 5 Experimental nonlinear outputs and software-hardware co-inference results. (a1–d2) Representative comparisons between experimental inputs and outputs on the two benchmark datasets, where the red curves indicate the experimental inputs, the blue curves indicate the hardware-measured activation outputs, and the orange curves indicate the software-expected activation outputs; (e) Experimental activation mismatch heatmap for the KIBA dataset; (f) Activation

mismatches for each molecule in the KIBA dataset; (g) Comparison between software-hardware co-inference and software-only inference results on the KIBA dataset.

We feed the hardware activation output generated by the DFB-SA laser back to the software side to replace the corresponding software LIF activation values, and then complete software-hardware co-inference through the subsequent network layers, drug–target feature fusion module, and regression prediction module. Figure 5(g) compares the predicted affinity values from software-only inference and software-hardware co-inference for five test samples in the KIBA dataset. On the Davis dataset, no activation mismatches are observed in the selected subset, and the MSE values of software-only inference and software-hardware co-inference for the five test drug–target pairs are both 0.1803. On the KIBA dataset, the software-only inference achieves an MSE of 0.4339, whereas the software-hardware co-inference achieves an MSE of 0.4133.

Most missed activations from the KIBA hardware experiment occur when pre-LIF inputs are relatively close to the software firing threshold, as further analyzed in Supplementary Material S1.4 and Supplementary Fig. S2. Further refinement of the physical threshold alignment or adjustment of the input scaling may reduce some missed activations by bringing the hardware spiking responses closer to the software reference outputs. However, such adjustments may also alter other activation outputs. Since these activation patterns are subsequently processed by the remaining network layers and regression module, their influence on the final affinity predictions depends on the corresponding feature representations and downstream network computations. Therefore, improved activation consistency does not necessarily translate into a proportional reduction in prediction error.

The MSE difference observed on this limited subset does not establish that hardware activation generally improves predictive accuracy. Taken together, the results show that DFB-SA-generated activation outputs can be successfully integrated into the downstream software network, yielding affinity predictions with MSE values comparable to those of software-only inference on the selected subsets. These results support the feasibility of the proposed software–hardware co-inference framework.

In addition, we evaluate the energy consumption and latency of the photonic nonlinear activation stage by considering the major optoelectronic hardware components. Based on the actual power consumption values of the hardware components used in the experimental platform, the system-level power consumption is estimated for a hypothetical parallel configuration comprising 128 DFB-SA devices for Davis and 78 devices for KIBA, although the experimental validation is performed using a single DFB-SA laser. The experimentally characterized photonic nonlinear activation-stage latency is approximately 2.5 μs/sample for both datasets. Combining this latency with the component-level power values, the corresponding energy consumption is estimated to be 242.45 μJ/sample for Davis and 176.08 μJ/sample for KIBA. The detailed power consumption and latency calculations are provided in Supplementary Material S1.5. Although directly comparable hardware benchmarks for DTA-related photonic activation are currently unavailable, we include Spiker, an FPGA-based electronic SNN accelerator, as a reference. Spiker reports an energy consumption of 13 mJ/sample and an inference latency of 215 μs/sample for MNIST image classification [54]. Compared with these reported values, the proposed P-SpikeDTA architecture exhibits lower estimated energy consumption and shorter activation latency, highlighting the low-energy and low-latency potential of the proposed photonic activation approach. Although the two systems address different computational tasks, this comparison provides a useful reference for evaluating the efficiency of different SNN hardware implementations rather than a strict performance benchmark.

### 3.4 Analysis of numerical spike outputs based on the Yamada model

To further elucidate the threshold activation behavior of the DFB-SA laser at the device dynamics level, we perform numerical simulations of spike outputs for all 5,010 Davis and 19,709 KIBA test samples using the Yamada model. Given the large number of simulated activation outputs, Figure 6 shows representative results for four selected channels, corresponding to the hardware activation examples in Figs. 5(a1)–5(d2), with left and right columns depicting the external optical injection signals and the corresponding numerical spike outputs of the DFB-SA laser, respectively. Specifically, Figs. 6(a1) and 6(a2) correspond to channel 4 in the fourth molecule of the Davis test set, and Figs. 6(b1) and 6(b2) correspond to channel 120 in the second molecule of the Davis test set. Figures 6(c1) and 6(c2) correspond to channel 28 in the fifth molecule of the KIBA test set, and Figs. 6(d1) and 6(d2) correspond to channel 16 in the third molecule of the KIBA test set. The Yamada-model numerical simulations achieve 100% activation accuracy across the complete Davis and KIBA test sets, with all simulated activation outputs matching the corresponding software LIF reference outputs, supporting the theoretical feasibility of precise nonlinear activation enabled by the DFB-SA laser.

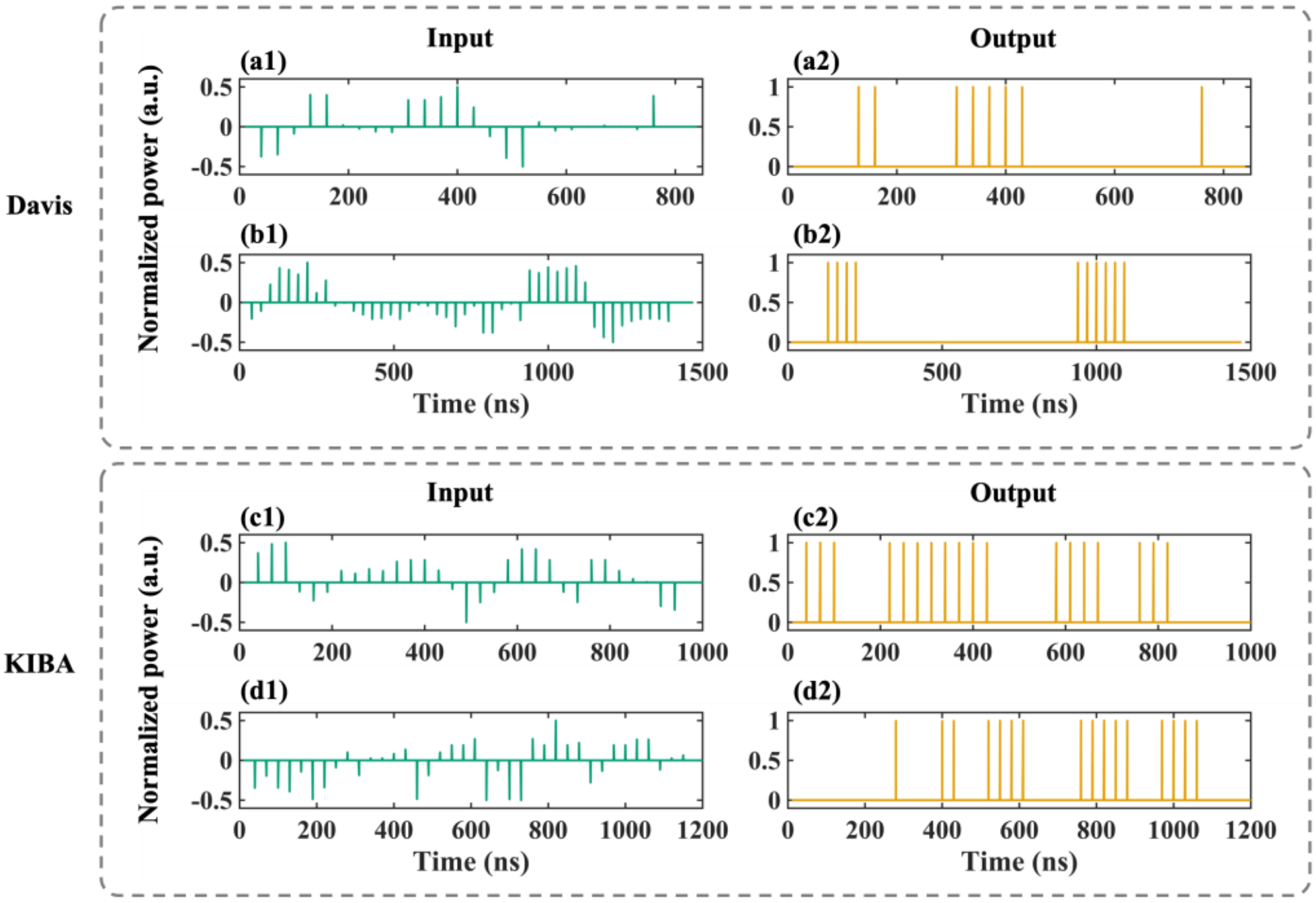

Fig. 6 Numerical spike outputs based on the Yamada model. (a1, a2) Numerical spike outputs for channel 4 of the fourth molecule of the Davis test set; (b1, b2) numerical spike outputs for channel 120 of the second molecule of the Davis test set; (c1, c2) numerical spike outputs for channel 28 of the fifth molecule of the KIBA test set; (d1, d2) numerical spike outputs for channel 16 of the third molecule of the KIBA test set. Left column: external optical injection signals; right column: corresponding DFB-SA laser spike outputs.

Although the Yamada model simulations cover the complete Davis and KIBA test sets, physical activation is validated only for one intermediate graph layer and five drug–target pairs per dataset. These numerical simulations provide broader support for the feasibility of DFB-SA-based nonlinear activation but cannot replace large-scale hardware validation. Previous work has demonstrated the integration of MZI-based linear computation and DFB-SA-based nonlinear spiking activation within a photonic computing layer[22]. Nevertheless, extending such implementations to complete multi-layer spiking graph networks remains challenging and requires further hardware integration and larger-scale validation.

# 4. Discussion

Recent DTA models, including MGraphDTA, 3DProtDTA, and PocketDTA, differ in their network architectures and input representations. Although some adopt commonly used benchmark splits, differences in data preprocessing and optimization protocols limit the direct comparability of their published results with ours. A rigorous comparison would require retraining these models under a unified protocol, which is beyond the scope of this study. Accordingly, P-SpikeDTA focuses on integrating spiking computation into DTA prediction and demonstrating the feasibility of DFB-SA-based photonic nonlinear activation through software–hardware co-inference, rather than pursuing state-of-the-art predictive accuracy as its primary objective. Future work will explore DTA models with improved predictive performance that remain compatible with photonic computing, followed by comprehensive benchmarking against state-of-the-art models under unified experimental protocols.

Within this hardware-oriented framework, the choice of time-step configuration serves as a pivotal design parameter because it affects both the model’s predictive behavior and the implementation complexity of downstream photonic activation. Therefore, selecting an appropriate time-step configuration requires balancing predictive accuracy and hardware implementation feasibility.

**Table 2** Performance comparison of the P-SpikeDTA model under different time steps.

| Dataset | Model | T | MSE ↓ | CI ↑ |
| --- | --- | --- | --- | --- |
| Davis | P-SpikeDTA | 1 | 0.236 ± 0.002 | 0.893 ± 0.003 |
| | | 2 | **0.226 ± 0.005** | **0.895 ± 0.002** |
| | | 4 | 0.231 ± 0.003 | 0.893 ± 0.002 |
| KIBA | P-SpikeDTA | 1 | **0.134 ± 0.001** | 0.893 ± 0.001 |
| | | 2 | 0.134 ± 0.002 | **0.895 ± 0.001** |
| | | 4 | 0.136 ± 0.001 | 0.893 ± 0.001 |

Bold values indicate the best performance for each metric, and ↑/↓ indicates that a larger/smaller value corresponds to better model performance.

Table 2 compares the performance of P-SpikeDTA under different time steps. Overall, extending the time-step count does not produce consistent performance improvements. On the Davis dataset, increasing the time step from $T = 1$ to $T = 2$ reduces MSE from 0.236 to 0.226 and yields a marginal gain in CI from 0.893 to 0.895. A further increment to $T = 4$, however, reverses this trend, with MSE rising to 0.231 and CI falling back to 0.893. On the KIBA dataset, MSE remains unchanged at 0.134 for $T = 1$ and $T = 2$, with the latter delivering a slight CI uplift; expanding to $T = 4$ increases MSE to 0.136. These findings suggest that a longer spiking temporal window does not consistently enhance DTA prediction performance, and may instead introduce additional spike noise and computational overhead[55].

To further evaluate the hardware implications of different time-step configurations, we estimate the activation-stage latency, energy consumption, and DFB-SA resource requirements for $T = 1$, $T = 2$, and $T = 4$, as detailed in Supplementary

Material S1.5.3. Under the assumptions of sequential time-step execution and constant operating power, the estimated activation-stage latency increases from 2.5 μs/sample at $T = 1$ to 5.0 μs/sample at $T = 2$ and 10.0 μs/sample at $T = 4$, while the corresponding energy consumption increases approximately twofold and fourfold, respectively, for both datasets. The assumed numbers of DFB-SA devices remain unchanged through hardware reuse. While $T = 2$ exhibits slight advantages in some metrics, it incurs approximately twice the estimated activation-stage latency and energy consumption of $T = 1$, whereas $T = 4$ introduces approximately four times these costs without further predictive improvements over $T = 2$. Considering the predictive results alongside the estimated hardware overhead, $T = 1$ is adopted as the primary hardware-oriented configuration because it maintains competitive predictive performance with lower estimated activation-stage latency and energy consumption under the current implementation conditions.

Although the current hardware validation focuses on $T = 1$, the algorithm-level experiments with $T = 2$ and $T = 4$ provide a basis for further investigating multi-time-step spiking computation. Future work will explore photonic hardware implementations supporting multiple time steps, to incorporate temporal integration into the physical activation process and further bridge spiking dynamics with photonic neuromorphic computation.

Building on our time-step configuration analysis, we next evaluate the generalization capability of P-SpikeDTA under more challenging unseen-entity settings. In practical drug screening scenarios, models often need to predict affinities for new drugs, new targets, or entirely new drug–target combinations that do not appear in the training set[16]. To this end, we adopt three canonical cold-start evaluation settings: cold drug, cold target, and all cold. All three cold-start evaluations are conducted entirely in software to assess the algorithmic generalization capability of P-SpikeDTA. Detailed settings for this generalization analysis are provided in Supplementary Material S1.6. Tables 3 and 4 present the corresponding generalization results on the Davis and KIBA datasets, respectively. Complete performance results, including Pearson and Spearman correlation coefficients and results under different time steps, are listed in Supplementary Tables S5 and S6.

**Table 3** Generalization results under unseen-entity settings on the Davis dataset.

| Setting | Methods | MSE ↓ | CI ↑ |
| --- | --- | --- | --- |
| Cold drug | GraphDTA | 0.553 ± 0.010 | 0.728 ± 0.013 |
| | Enhanced GraphDTA (Ours) | **0.504 ± 0.027** | **0.759 ± 0.019** |
| | P-SpikeDTA (Ours) | 0.524 ± 0.013 | 0.738 ± 0.028 |
| Cold target | GraphDTA | 0.510 ± 0.020 | 0.720 ± 0.020 |
| | Enhanced GraphDTA (Ours) | **0.327 ± 0.009** | **0.820 ± 0.005** |
| | P-SpikeDTA (Ours) | 0.425 ± 0.011 | 0.776 ± 0.015 |
| All cold | GraphDTA | 0.469 ± 0.010 | 0.644 ± 0.047 |
| | Enhanced GraphDTA (Ours) | **0.445 ± 0.002** | **0.698 ± 0.014** |
| | P-SpikeDTA (Ours) | 0.454 ± 0.018 | 0.668 ± 0.022 |

Bold values indicate the best performance for each metric, and ↑/↓ indicates that a larger/smaller value corresponds to better model performance.

**Table 4** Generalization results under unseen-entity settings on the KIBA dataset.

| Setting | Methods | MSE ↓ | CI ↑ |
|---|---|---|---|
| Cold drug | GraphDTA | 0.399 ± 0.013 | 0.768 ± 0.008 |
| | Enhanced GraphDTA (Ours) | 0.376 ± 0.005 | 0.784 ± 0.002 |
| | P-SpikeDTA (Ours) | **0.353 ± 0.007** | **0.796 ± 0.004** |
| Cold target | GraphDTA | 0.472 ± 0.011 | 0.706 ± 0.008 |
| | Enhanced GraphDTA (Ours) | 0.402 ± 0.012 | 0.749 ± 0.010 |
| | P-SpikeDTA (Ours) | **0.386 ± 0.005** | **0.766 ± 0.009** |
| All cold | GraphDTA | 0.590 ± 0.013 | 0.625 ± 0.014 |
| | Enhanced GraphDTA (Ours) | 0.551 ± 0.010 | 0.661 ± 0.005 |
| | P-SpikeDTA (Ours) | **0.524 ± 0.017** | **0.686 ± 0.014** |

Bold values indicate the best performance for each metric, and ↑/↓ indicates that a larger/smaller value corresponds to better model performance.

Regarding MSE performance under unseen-entity conditions, P-SpikeDTA exhibits competitive generalization capability at the algorithmic level across all three cold-start evaluation settings. On the Davis dataset, Enhanced GraphDTA yields the lowest MSE across the cold drug, cold target, and all cold settings, reaching 0.504, 0.327, and 0.445, respectively. Although P-SpikeDTA does not surpass Enhanced GraphDTA on this dataset, it achieves lower mean MSE than the original GraphDTA baseline, with MSE decreasing from 0.553 to 0.524, 0.510 to 0.425, and 0.469 to 0.454 across the three settings. These differences from GraphDTA are not statistically significant (Holm-adjusted $p > 0.05$), whereas the difference from Enhanced GraphDTA is significant only in the cold-target setting (Holm-adjusted $p = 0.0025$). This may be partly related to the limited number of compounds (68) and highly skewed affinity distribution in Davis, where 20,931 of the 30,056 affinity values are concentrated at pKd = 5 [5], potentially making generalization to unseen entities more challenging. On the KIBA dataset, P-SpikeDTA achieves the lowest MSE across all three settings, with values of 0.353, 0.386, and 0.524 for the cold drug, cold target, and all cold settings, respectively, yielding lower mean MSE than both the original GraphDTA and Enhanced GraphDTA. Compared with GraphDTA, these MSE reductions are statistically significant across all three settings (Holm-adjusted $p = 0.0429$, 0.0027, and 0.0123, respectively), with significant CI improvements also observed in the cold-target and all-cold settings (Holm-adjusted $p = 0.0128$ and 0.0107, respectively). The differences from Enhanced GraphDTA are not statistically significant ($p > 0.05$). These results suggest that P-SpikeDTA retains competitive generalization capability under unseen-entity settings, although its performance varies across datasets, with more favorable results on KIBA than on Davis.

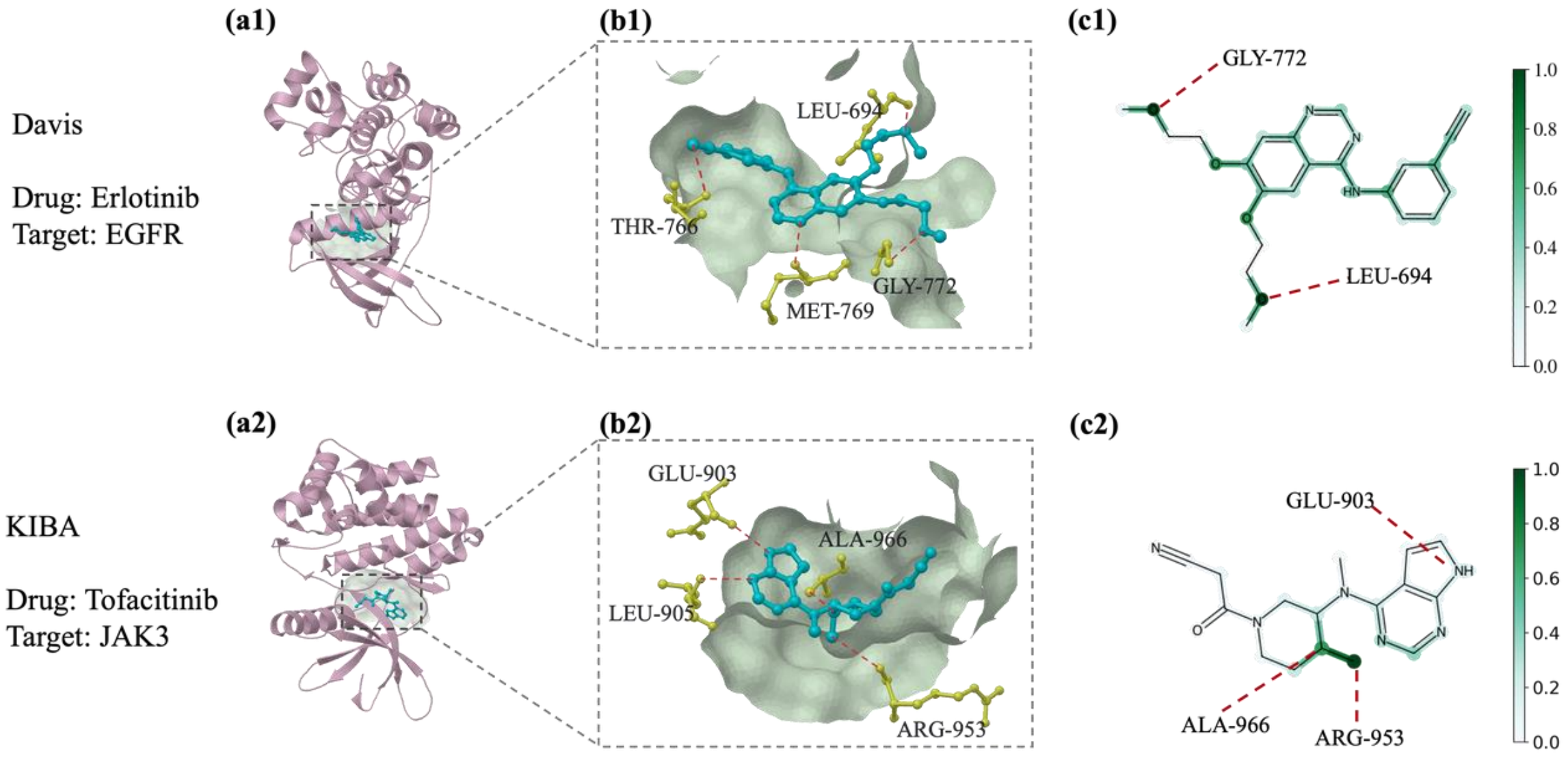

Fig. 7 Structural comparison of P-SpikeDTA-derived atom-importance patterns with experimentally determined protein–ligand co-crystal structures. (a1, a2) Overall protein–ligand complexes of Erlotinib–EGFR (PDB ID: 1M17) and Tofacitinib–JAK3 (PDB ID: 3LXK), respectively, with proteins shown in pink and ligands in cyan. (b1, b2) Enlarged views of the corresponding binding pockets, with binding pockets shown in translucent green, selected contacting residues in yellow, and representative ligand–protein contacts indicated by red dashed lines. (c1, c2) Atom-importance maps of Erlotinib obtained using GAT attention (Davis) and Tofacitinib obtained using GCN gradient saliency (KIBA), respectively, where darker green indicates higher normalized atom importance. Red dashed lines in (c1) and (c2) indicate the spatial correspondence between model-highlighted ligand atoms and the contacting residues shown in (b1) and (b2), respectively.

Model interpretability provides additional insights into the molecular features underlying DTA predictions. Figure 7 presents the atom-level interpretability analysis of P-SpikeDTA, focusing on its drug graph encoding branch, which also supplies the intermediate representations used for DFB-SA-based physical activation in the software–hardware co-inference framework. For the Davis-GAT configuration, attention weights reflect the relative importance of atomic neighborhoods during graph message passing, whereas for the KIBA-GCN configuration, gradient-based saliency characterizes the sensitivity of affinity predictions to atomic features [56]. To provide external structural evidence, two experimentally determined co-crystal structures were selected: Erlotinib–EGFR (PDB ID: 1M17) [57] and Tofacitinib–JAK3 (PDB ID: 3LXK) [58]. The model-derived atom-importance scores were mapped onto the corresponding crystallographic ligand atoms, and the protein–ligand complexes were visualized using PyMOL [59]. As shown in Fig. 7, relatively high-importance atoms within the oxygen-containing groups of drug erlotinib exhibit spatial correspondence with target EGFR contact regions involving residues such as LEU-694 and GLY-772. Similarly, selected atoms in the ring structure of drug tofacitinib receive relatively high importance scores and are located near target JAK3 contact residues, including ALA-966 and ARG-953. These qualitative correspondences provide structural support for the molecular features highlighted by P-SpikeDTA and offer useful insights for interpreting affinity predictions and identifying potentially relevant molecular regions in drug–target interaction analysis.

# 5. Conclusions

In this work, we present P-SpikeDTA, a photonic neuromorphic spiking graph framework for drug–target affinity prediction, and establish a software-hardware co-inference framework that integrates DTA graph representation learning, low-time-step spiking computation, and DFB-SA-based photonic activation. At the algorithmic level, we propose the Enhanced GraphDTA backbone via structural reconstruction of the protein-encoding branch, which reduces prediction errors on both the Davis and KIBA benchmarks and provides a robust baseline for subsequent spiking modeling. Building on this backbone, P-SpikeDTA with dual-stream SNN modules maintains competitive predictive performance under the single-time-step configuration. At the hardware level, we experimentally validate accurate physical activation of intermediate graph representations using the DFB-SA laser on selected test subsets, achieving hardware activation accuracies of 100% on Davis and 98.34% on KIBA. When the hardware activation outputs are fed back to the software side, the resulting software-hardware co-inference achieves MSE-based affinity prediction results comparable to software-only inference on the selected test subsets. The estimated energy consumption of the photonic nonlinear activation stage is 242.45 μJ/sample for Davis and 176.08 μJ/sample for KIBA under the assumed parallel DFB-SA configuration, with an activation-stage latency of approximately 2.5 μs/sample for both datasets. Numerical spike outputs from the Yamada model further fully match with expected spike responses, supporting the feasibility of DFB-SA activation-stage implementation. In addition, the time-step ablation study supports the rationale for the single-time-step configuration; the cold-start evaluations indicate that P-SpikeDTA retains competitive generalization capability at the algorithmic level under unseen-entity settings, although its performance varies across datasets; and the interpretability analysis compares model-derived atom-importance patterns with experimentally determined drug–target co-crystal structures, providing additional insights into the molecular features highlighted by P-SpikeDTA. Taken together, this approach lays a theoretical and experimental foundation for developing low-latency and energy-efficient photonic neuromorphic frameworks for intelligent drug discovery.

## Acknowledgements

We are grateful for financial support from the National Natural Science Foundation of China (No.62535015, 62575231), the National Science Foundation for Young Scientists of China under Grant (62404173) and Xidian University Specially Funded Project for Interdisciplinary Exploration (TZJH2024009).

## Author contributions

S Wang: experiments, visualization, measurements, data curation, writing-original draft preparation; S Y Xiang: conceptualization, simulations, funding acquisition, revision; Y H Chen: methodology, validation, data curation; X T Zeng, Y N Han, W T Yu: visualization, data curation, revision; G G Liang, J L Deng: experiments, measurements, visualization; Y H Zhang, X X Guo: investigation, data curation, revision; Y Hao: supervision.

## Competing interests

The authors declare no competing financial interests.